\documentclass[11pt]{article}
\usepackage[final]{acl}
\usepackage{times}
\usepackage{latexsym}
\usepackage[T1]{fontenc}
\usepackage[utf8]{inputenc}
\usepackage{microtype}
\usepackage{inconsolata}
\usepackage{graphicx}
\usepackage{times}
\usepackage{soul}
\usepackage{url}
\usepackage{amsmath}
\usepackage{amsthm}
\usepackage{booktabs}
\usepackage{algorithm}
\usepackage{algorithmic}
\usepackage{tcolorbox}
\usepackage[table]{xcolor}
\usepackage[switch]{lineno}
\usepackage{pifont}
\usepackage{booktabs,tabularx,array,amssymb,pifont}
\usepackage{multirow}
\usepackage{booktabs}
\usepackage{tabularx}
\usepackage{array}
\usepackage{float}

\newcolumntype{Y}{>{\raggedright\arraybackslash}X}
\title{Multimodal Learning Analytics for Engagement Pattern Recognition in Collaborative Learning}

\author{
\shortstack{
Stella Xin Yin\textsuperscript{\ding{171}*}, Zhengyuan Liu\textsuperscript{\ding{118}}\thanks{\ Equal contribution.},
Dion Hoe-Lian Goh\textsuperscript{\ding{171}},
Nancy F. Chen\textsuperscript{\ding{118}}
}\\
\textsuperscript{\ding{171}} Nanyang Technological University, Singapore\\
\textsuperscript{\ding{118}} Agency for Science, Technology and Research (A*STAR), Singapore}

\begin{document}
\maketitle

\begin{abstract}
Understanding student engagement in collaborative learning environments requires capturing multimodal interactions that unfold dynamically over time. Traditional assessments rely on static, outcome-based measures that fail to reveal the underlying mechanisms of active learning. While recent advances in multimodal learning analytics (MMLA) have begun addressing these limitations, existing approaches mainly focus on individual learners, prioritize visual signals over conversational dynamics, and reduce rich behavioral data to numerical predictions. In this paper, we address these gaps by introducing a novel hierarchical MMLA framework that leverages large language models to dynamically recognize engagement patterns in collaborative settings. Our approach moves beyond static scoring by integrating verbal dialogue and non-verbal behavioral cues, and identifies and represents evolving engagement trajectories in an interpretable, descriptive form. We demonstrate the framework's effectiveness on a dataset of 1,072 video recordings from 13 groups performing 102 pair-programming tasks in a computational thinking course. Results show that the framework effectively extracts and aggregates multimodal features to track engagement patterns. Our work presents a novel method for gaining actionable, data-driven insights into collaborative learning processes, with significant implications for pedagogical practice and intervention design.
\end{abstract}

\section{Introduction}
Student engagement plays an important role in shaping learning experience, influencing not only what learners achieve but also how they achieve it \cite{fredricks2016student}. Particularly, engagement level is closely related to participation depth, interaction richness, learning satisfaction, and overall educational outcomes that extend beyond test performance alone \cite{fredricks2004school}. However, most traditional engagement assessments, such as self-report questionnaires and teacher observations, are static, subjective, and retrospective \cite{hazzam2023student,bergdahl2020engagement}. They fail to capture the dynamic, moment-to-moment processes in learning. In contrast, process-oriented analysis provides a more nuanced view, revealing specific behaviors and mechanisms that drive productive knowledge acquisition \cite{di2018signals}. Such insights can inform pedagogical practices, intervention strategies, and group formation.

The need for process-oriented analysis becomes particularly necessary in collaborative learning environments. During collaboration, engagement is not merely the sum of individual behaviors and attitudes. It emerges through social interaction, shared goal pursuit, and the distributed construction of knowledge \cite{nasir2022many,scardamalia2006knowledge,jarvela2016socially}. As a result, engagement in collaborative contexts is inherently more complex to observe and analyze. The existing work on engagement analysis emphasizes non-verbal cues such as gaze, facial expression, and gesture \cite{chen2023mdnn,grafsgaard2013automatically,savchenko2022classifying}. While important, these cues provide only a partial account of learning interactions. Verbal communication is central to collaborative learning, since dialogue conveys knowledge process and shapes the trajectory of group activity. Moreover, most approaches focus on static images or short video segments, constrained by model capabilities \cite{gupta2016daisee,schneider2020relationships}. This limits the ability to capture the continuous, evolving nature of engagement as it unfolds across time and participants. Another limitation lies in the scoring-based scheme. Previous studies treat engagement as a unidimensional construct rated on Likert scales, which neglects the complexity of interaction and lacks interpretability \cite{sun2023temporal,savchenko2022classifying,chen2023mdnn}. As a result, teachers and curriculum designers receive aggregate scores with little actionable insight for targeted interventions.

To address these challenges, we propose a novel MMLA framework with a nested temporal structure, leveraging the capabilities of large language models (LLMs) to dynamically recognize engagement patterns in collaborative settings. Our approach integrates verbal and non-verbal modalities across multiple participants, identifies evolving engagement trajectories at different time-scale levels, and provides interpretable patterns that can inform pedagogical practices. Through this approach, we aim to deepen the understanding of collaborative engagement and open new directions for data-driven educational research. We demonstrate our framework’s effectiveness by analyzing 1,072 video recordings from 13 groups completing 102 pair-programming tasks in a computational thinking course. Our dataset consists of verbal dialogue and non-verbal behavioral cues for evaluating collaborative engagement. 
Through experiment and analysis, we address the research question: To what extent can the proposed MMLA framework accurately identify and synthesize multi-scalar engagement patterns from raw multimodal data?\footnote{This paper extends our earlier conference study \cite{yin2026engagement}. The present study provides more detailed methodological descriptions, reports additional findings on multimodal engagement assessment and students’ engagement trajectories, and expands the discussion of implications for instructional support in collaborative learning.}

\section{Literature Review}

\subsection{Engagement in Learning Process. }Engagement is defined as the involvement of a student's cognitive and emotional energy to accomplish learning tasks \cite{schunk2012learning}. It plays an important role in learning as it shapes how students participate in learning activities, achieve academic success, and influence learning satisfaction and persistence \cite{fredricks2004school}. Research demonstrates that high engagement serve as a protective factor against student boredom, disaffection, and dropout rates \cite{wang2014school}. Learning theory conceptualizes engagement into three dimensions: behavioral, cognitive, and emotional \cite{fredricks2004school}. \textit{Behavioral engagement} refers to observable behaviors, such as effort, persistence, and help-seeking. \textit{Cognitive engagement} refers to how deeply, critically, and creatively students think about the learning content. \textit{Emotional engagement} relates to students' interest, value, and affect when learning or completing tasks. Prior studies showed that three dimensions of engagement significantly impact students' learning performance, learning satisfaction, sense of competence, continued interest, and willingness to engage in future learning opportunities \cite{bergdahl2020engagement,hazzam2023student}.

\subsection{MMLA in Collaborative Learning. }
Multimodal Learning Analytics (MMLA) received increasing popularity in recent years \cite{ouhaichi2023research} and has been applied to diverse collaborative learning contexts, including K-12 programming class \cite{ouyang2022applying}, university computer science course \cite{xu2023multimodal}, mathematics education \cite{moon2024using}, and STEM project-based learning \cite{spikol2017estimation}. These studies have employed MMLA to examine collaborative patterns, scaffolding effects, emotional dynamics, and performance prediction. For example, \citet{ouyang2022applying} used MMLA to analyze the immediate and delayed effects of instructor scaffolding strategies. \citet{xu2023multimodal} identified four collaborative clusters among pair programmers based on process and summative assessments. \citet{moon2024using} explored how collaborative discourse behaviors and emotional indicators interplayed with lesson evaluation performance. \citet{spikol2017estimation} investigated which features of student group work best predicted team success in open-ended tasks. These studies have advanced understanding of how learners interact, communicate, and emotionally engage during collaboration, and also establishing methodological foundations for capturing and analyzing multimodal data. 

\subsection{Data Modalities in MMLA. }
Learning is inherently multimodal, involving diverse communication channels. Video data provides rich information about non-verbal communication, including body postures, gestures, facial expressions, and spatial positioning. Research has demonstrated that these non-verbal behaviors indicate engagement and collaboration quality. \citet{whitehead2025utilizing} applied vision models for automated posture analysis, and \citet{schneider2020relationships} found significant relationships between body postures and collaboration states using Kinect sensors. \citet{zhou2024detecting} and \citet{nasir2022many} showed that gestures, postures, and spatial positioning correlate with learning outcomes by integrating video, audio, and log data. Audio data captures spoken dialogue interactions as primary indicators of participation and engagement. For example, \citet{cao2023comparative} analyzed collaborative discourse through automatic speech recognition, examining off-task utterances and talk moves. \citet{yin2025scaling} created a three-dimensional coding scheme classifying dialogue patterns across task-related, social-emotional, and off-task interaction, revealing relationships between dialogue patterns and collaborative learning performance.

\section{Learning Context}

\noindent\textbf{Participants and Ethical Considerations.}
Following ethical approval (IRB-2024-062), we recruited 26 students for attending a programming course. To protect data privacy, all analysis models were deployed and run in a local computing environment. We also acknowledge that predictions generated by LLMs may vary due to factors such as demographic differences and noisy inputs; therefore, the resulting predictions should be interpreted with appropriate caution.

\noindent\textbf{Course Structure.}
The programming course consisted of four learning sessions. Each session included approximately 25 pair-programming tasks completed on \texttt{Code.org}, a web-based visual programming platform.
Session 1 introduced the concept of sequencing. Session 2 reinforced sequencing and introduced debugging skills. Session 3 introduced loops through activities involving drawing shapes and creating art. Session 4 focused on events, using Star Wars characters to design games that integrated concepts learned in previous sessions. Each session included 45 minutes of pair-programming practice. Students worked in pairs on shared laptops and alternated between the roles of driver and navigator. The driver controlled the keyboard and mouse and wrote the code, whereas the navigator observed the programming process, identified errors, and offered suggestions.

\noindent\textbf{Survey Instrument.} We measured students' engagement from three dimensions: behavioral engagement (3 items, $\alpha$ = .82), emotional engagement (4 items, $\alpha$ = .90), and cognitive engagement (3 items, $\alpha$ = .79) \cite{yin2025decoding}.

\noindent\textbf{Data Collection.}
We used OBS software with the laptop's built-in camera and microphone to capture multimodal data during the pair-programming activities. The video recordings captured students' facial expressions, gaze behaviors, and verbal interactions. To protect participants' privacy, all recordings were de-identified using participant codes and cropped to retain only the facial and upper-body regions of each pair, excluding the broader classroom environment and other groups. In total, 1,072 video clips were collected for engagement analysis \cite{yin2026engagement}.

\section{The Proposed MMLA Framework}
\begin{figure*}[t!]
\includegraphics[width=\linewidth]{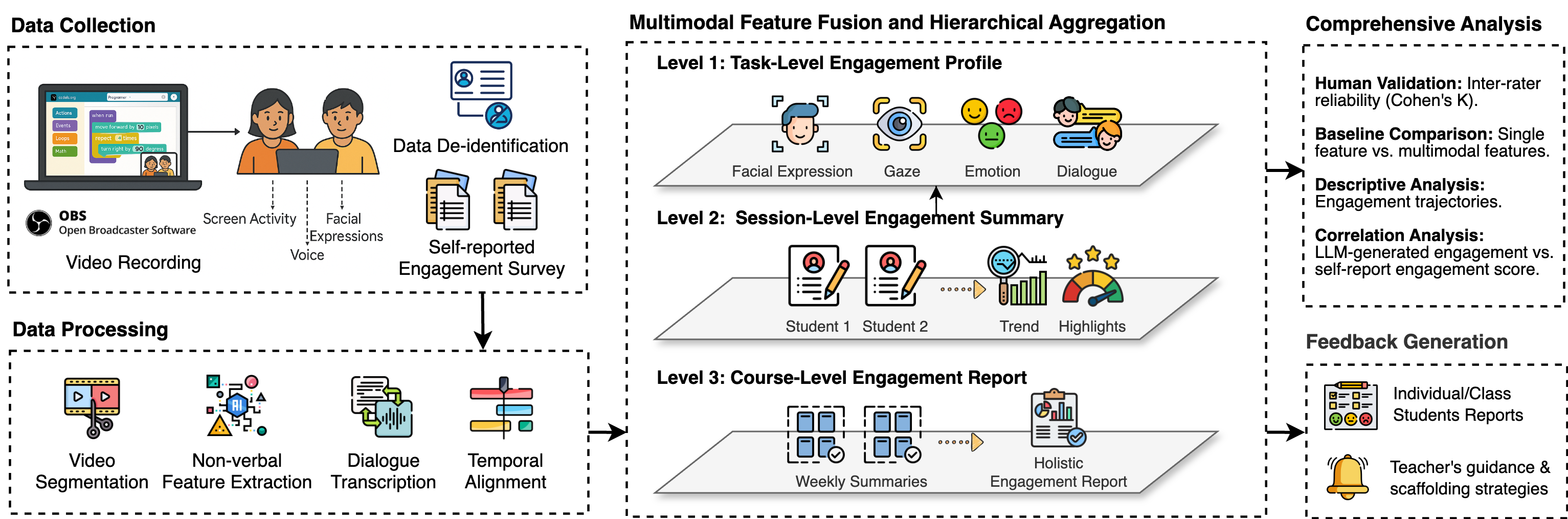}
\caption{MMLA framework for dynamic engagement pattern recognition.}
\label{Fig:framework}
\vspace{-0.4cm}
\end{figure*}

Figure \ref{Fig:framework} illustrates the proposed MMLA framework for engagement pattern recognition. The pipeline integrates multimodal data collection and processing to align behavioral, visual, and verbal signals. These signals are analyzed through a three-level architecture that progresses from task-level engagement profiles to session-level summaries and course-level reports. The following subsections provide details of each components.

\subsection{Data Processing}
\noindent\textbf{Video Segmentation.}
Video recordings are segmented at the task level, which serves as the minimal unit of analysis for engagement detection. This allows engagement patterns to be examined within each learning activities while maintaining contextual information.

\noindent\textbf{Multimodal Feature Extraction.}
Facial action, gaze-related cues, emotion status, and verbal features are extracted from video data. These data sources provide evidence of the behavioral, emotional, and cognitive dimensions of engagement. In this study, We did not include gesture features, as the pair programming setting involved with minimal large-scale body movements. Students primarily remained seated and focused on the screen. 

\textbf{1) Facial Action.}
In the Facial Action Coding System (FACS), some Action Units (AUs) show significant correlations with engagement, indicating cognitive load, emotional valence, and attention focus \cite{grafsgaard2013automatically,d2010multimodal,chen2023mdnn}. Following previous work \cite{chen2023mdnn}, we selected 12 AUs for the collaborative task. AU1 (inner brow raiser), AU2 (outer brow raiser), and AU5 (upper lid raiser) represent the ``wide-eyed'' expression related to moments of realization or confusion. AU4 (brow lowerer) and AU7 (lid tightener) indicate concentration and focus, serving as key components in expressions of cognitive effort. AU6 (cheek raiser), AU12 (lip corner puller), and AU14 (dimpler) are facial indicators of positive engagement. Conversely, AU15 (lip corner depressor) indicates sadness, and AU17 (chin raiser) indicates doubt and uncertainty. AU25 (lips part), AU26 (jaw drop), and AU27 (mouth stretch) represent mouth movements of active verbal communication during discussions.
    
\textbf{2) Gaze Direction Patterns}. Gaze direction is a reliable indicator of attention and learning engagement \cite{sharma2020eye}. Sustained visual attention to learning interfaces indicates high engagement. Conversely, gaze patterns away from learning content indicate disengagement and correlate with reduced learning effectiveness. Moreover, joint attention coordination between collaborative partners represents high engagement quality, as synchronized attention during pair programming enhances collaboration effectiveness.

\textbf{3) Emotion}. The seven-emotion classification (neutral, happiness, sadness, surprise, anger, disgust, fear) builds upon Paul Ekman's research \cite{ekman2013emotion} and serves as a reliable engagement indicator\cite{savchenko2022classifying,gupta2016daisee}. This emotion status complements the discrete AU analysis, which can be measured by emotional intensity using 0-1 scale. The higher numerical values indicate more intense emotional states.

\textbf{4) Verbal Communication}.
Conversations provide rich information about collaborative engagement. There are some basic indicators including speaking time distribution and turn-taking behaviors. In the semantic space, linguistic markers such as reasoning language (``because'', ``therefore''), uncertainty expressions (``maybe'', ``I think''), and collaborative discourse (``let's'', ``what if'') indicate the the depth of engagement and the quality of participation \cite{yin2025scaling}. Additionally, discussion content reveals topic focus and conceptual understanding progression throughout collaborative activities. In this study, we applied a collaborative talk coding scheme \cite{yin2025scaling} to label each students' utterances for later engagement rating.

\noindent\textbf{Temporal Alignment.}
All features are temporally aligned at the task level to ensure consistency across modalities and to support integrated multimodal analysis. Specifically, facial AUs and gaze directions are detected continuously as behavioral events assigned start and end timestamps. Dialogue segments are naturally bounded by utterance boundaries, marked by its temporal span. We align the heterogeneous streams using unified timestamps. This representation enables models to capture temporal dependencies across modalities. For instance, sustained screen gaze (00:19-00:35) co-occurring with elevated AU4 (brow lowering) and language markers (``because'', ``therefore'') provides evidence of focused cognitive engagement. 

\noindent\textbf{Engagement Mapping and Rating Rubric.} Drawing on \citet{fredricks2004school} theory, engagement is decomposed into three dimensions (i.e., cognitive, emotional, behavioral). We map the concepts with multimodal features and develop a 5-point evaluation rubric to quantify the frequency, intensity, and consistency of engagement indicators (see Appendix \ref{sec:appendixA}). \textit{Cognitive Engagement} reflects students' psychological investment in learning and internal regulatory processes. Behavioral indicators include concentration indicators in AU4\&7, sustained visual attention to learning resources, and collaborative dialogue featuring explanations, reasoning, and help-seeking. \textit{Emotional Engagement} captures affective involvement during collaborative learning. Indicators include positive AUs (e.g., smiling, cheek raising) and supportive dialogue patterns. Students showing frequent positive emotions, high-intensity happiness or surprise, and encouraging communication receive higher ratings, while negative emotions or neutral affect receive lower scores. \textit{Behavioral Engagement} evaluates active participation and observed effort invested in the task. Indicators include animated facial movements during speech, coordinated gaze patterns with partners, and task-relevant verbal contributions. Higher score is indicated by frequent active participation, strong joint attention coordination, and predominantly on-task utterances, while off-task behaviors and poor coordination result in lower ratings.

\subsection{Multimodal Feature Fusion and Temporal Aggregation}
The framework proposes a task-session-course structure that aligns with real-world curriculum. The task level refers to each task and serves as the minimal unit for engagement analysis. The session level aggregates all tasks within one session, while the course level represents the complete learning trajectory. This structure mirrors students' learning progression and enables instructors to examine engagement at multiple temporal scales.

\noindent \textbf{Level 1 Task-level Engagement Profile.} It generates individual engagement features of each pair programming task. For each session, facial AUs, gaze patterns, emotion status, and spoken utterances are listed chronologically. To reduce noise, we extract observable visual features with associated time spans rather than continuous per-second sampling. Student out-of-frame periods are also detected and noted. We then obtain each student's engagement score with representative evidence, according to the rating rubric.

\noindent \textbf{Level 2 Session-level Engagement Summary.} It aggregates task-level profiles to session-based student summary, with engagement score synthesized from all task-level observations and evidence. This layer yields engagement trend insights for each student, identifies peak collaboration moments, and highlights specific areas where students could improve in subsequent classes.

\noindent \textbf{Level 3 Course-level Engagement Report.} It merges session summaries into the final engagement report. This layer characterizes both individual and group-level engagement and provides a final score. The comprehensive report highlights each student's engagement evolution trajectory, collaboration moments, disengagement periods, and most importantly, provides evidence-based scaffolding strategy recommendations to inform instructional interventions.

\subsection{Model Setup and Engagement Analysis}
\noindent\textbf{Model Setup.} 
We employ Qwen3-Omni-30B-A3B-Instruct \cite{Qwen3-Omni} for multimodal feature extraction with precise, timestamp-grounded event localization. We select this model due to privacy and ethical considerations. Our dataset contains sensitive audiovisual recordings of children, and using closed-source, API-based models (e.g., Gemini, GPT-4o) would require transmitting raw biometric data to external servers, introducing unacceptable risks of data leakage and unauthorized processing. Qwen3-Omni, deployed on secure local infrastructure, ensures all sensitive information remains within our controlled environment.  To address context window limitations that impact model performance on long videos, we split each recording into 45-second chunks, process them with sufficient context, then realign timestamps and concatenate results to reconstruct the complete task-level log. We also adopted vision-enhanced speaker diarization \cite{cheng2024integrating}. 
For engagement analysis, we use Qwen3-30B-A3B-Thinking \cite{qwen3} with temperature set to 0.2 to reduce generation variance. At each temporal level, the model generates engagement ratings across cognitive, emotional, and behavioral dimensions with evidence-based justifications: \textit{task-level} profiles fuse 2–5 minute multimodal features into dimension-specific scores; \textit{session-level} summaries aggregate task ratings to identify engagement patterns and changes; \textit{course-level} reports integrate sessions data to track developmental trajectories, highlight engagement fluctuations, and provide targeted scaffolding strategies.

\noindent\textbf{Engagement Analysis.} We validated our framework through human annotation, ablation studies comparing individual modalities, temporal analysis of engagement trajectories, and correlation analysis between LLM-rated and self-reported engagement. 

1) \textbf{Human Validation.} Two raters annotated 10\% (100 out of 1072 videos) recordings from different groups. Raters labeled facial expressions, gaze direction, and emotion categories at 5-second intervals, transcribed dialogue with speaker roles, and rated engagement on a Likert scale after each task. Inter-rater reliability was calculated using Cohen's kappa. In addition, two education experts were invited to evaluate the LLM-generated engagement report (e.g., task highlights, session highlights, areas for development) on accuracy, relevance, and actionability using a 5-point scale.

2) \textbf{Baseline Comparison.} We conducted ablation studies by testing each modality (facial, gaze, emotion, dialogue) independently and comparing their engagement scores against the full multi-modal framework.

3) \textbf{Engagement Trajectory Analysis.} We examined individual engagement patterns through case study. Using representative case, we demonstrate how multimodal behavioral indicators (facial engagement, gaze patterns, dialogue contributions) are reflected in engagement report across time scales.

4) \textbf{Correlation Analysis.} We examined distributions of engagement scores across behavioral, emotional, and cognitive dimensions. Pearson correlation analysis assessed convergent validity between self-reported engagement scores and LLM-generated engagement scores.

\section{Results}

\subsection{Human Validation}
\label{ssec:human_validation_result}
Inter-rater reliability between the two human raters was $\kappa = 0.86$,
and average agreement between the human raters and the LLM-based
evaluation was $\kappa = 0.78$. Agreement scores were $\kappa = 0.71$ for
facial expressions and gaze patterns, $\kappa = 0.75$ for emotion
classification, $\kappa = 0.93$ for dialogue transcription, and
$\kappa = 0.72$ for engagement ratings. Experts rated the
LLM-generated engagement reports favorably for accuracy
($M = 3.9$), relevance ($M = 4.2$), and actionability ($M = 4.1$).
These findings provide evidence of agreement with human judgments
and expert-perceived report quality, supporting the use of
LLM-based evaluation in engagement analysis.

\subsection{Baseline Comparison Results}
We compared single-modality and multimodal approaches by providing
each modality separately as input to the models for task-level
engagement analysis. Single-modality approaches achieved lower
agreement with human ratings: facial expressions
($\kappa = 0.49$), gaze patterns ($\kappa = 0.54$), emotion
($\kappa = 0.47$), and dialogue ($\kappa = 0.57$).
The multimodal approach achieved higher agreement
($\kappa = 0.78$), suggesting that integrating modalities provides
a more comprehensive basis for engagement assessment.

\subsection{Engagement Trajectory Analysis}
\begin{figure*}[t!]
\includegraphics[width=\linewidth]{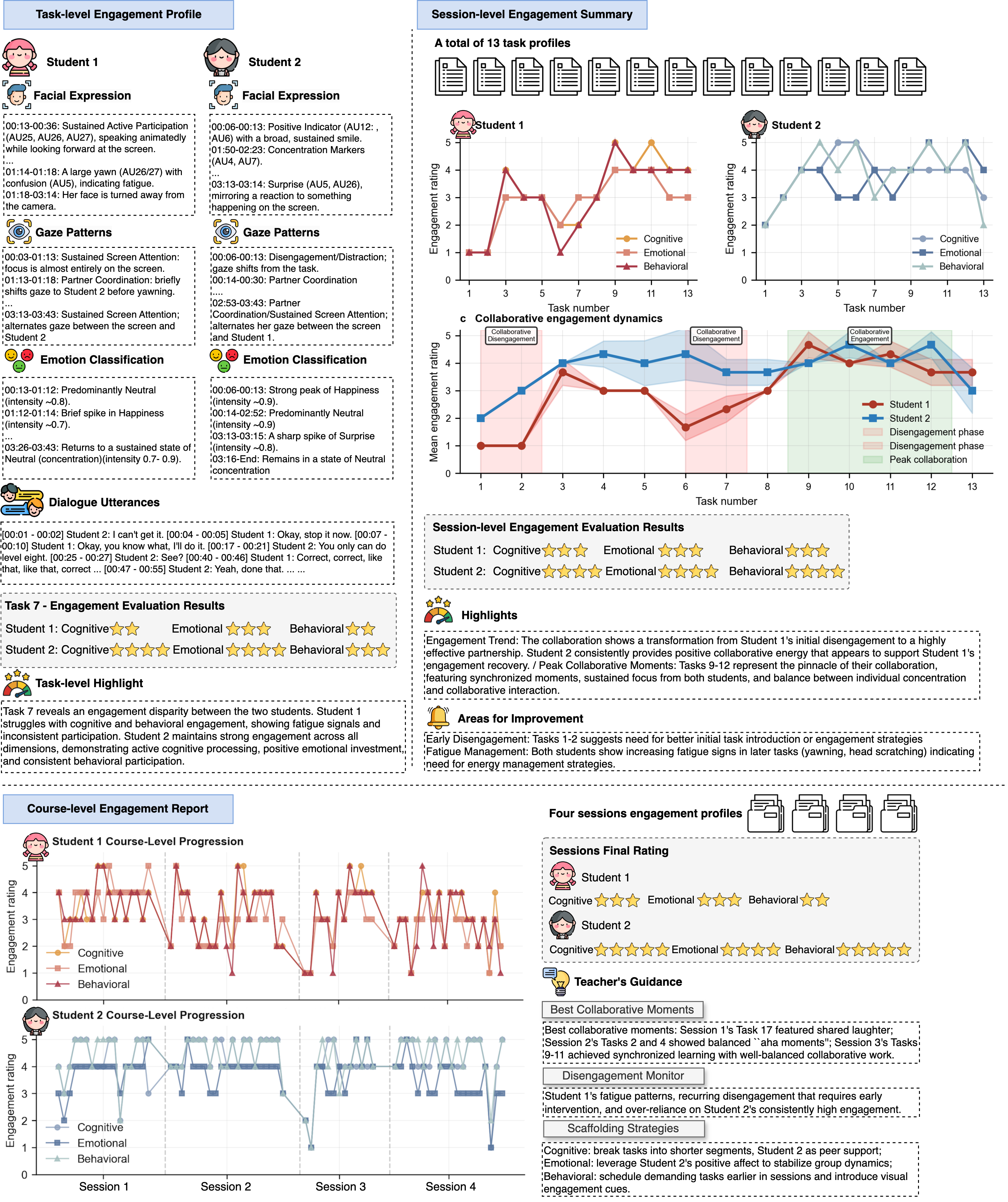}
\caption{Visualization of task-, session-, and course-level engagement for Group 8, illustrating individual trends, aggregated session-level patterns, and overall course engagement.}
\label{Fig:student}
\vspace{-0.3cm}
\end{figure*}

We use Group 8 as a case to illustrate the structure and analytical insights provided by engagement report. As shown in Figure \ref{Fig:student}, the report is organized into three parts.

\noindent \textbf{Level 1 Task-level Engagement Profile.} Two students' profiles are presented side by side, with features listed from top to bottom. Three non-verbal features are displayed as sequential timestamps with brief summaries of student behavior. Dialogue analysis complements behavioral features by capturing interaction dynamics. Based on these descriptive results, the LLM assigns engagement scores across cognitive, emotional, and behavioral dimensions and provides justifications grounded in the observed indicators. The task-level report concludes with a highlight, which is generated by synthesizing patterns from all feature categories to identify the most salient moments of engagement or disengagement during the task. This highlight helps instructor to quickly pinpoint learning moments without reviewing the entire session.

\noindent\textbf{Level 2 Session-level Engagement Summary.} The summary aggregates task-level profiles to reveal trends and distinct patterns. For Group 8, all 13 tasks were compiled into engagement trends for each student, as well as disengagement and peak engagement periods (where red areas indicate disengagement and green areas indicate peak engagement). This enables instructors to assess individual trajectories and group collaboration quality rapidly. The session highlights identify key aspects of student engagement evolution (e.g., Student 1's recovery from early disengagement, supported by Student 2's consistent positivity) and peak collaboration episodes where both students demonstrated synchronized high engagement. Finally, the section of areas for improvement helps instructors adjust targeted interventions, especially when students disengaged or fatigue.

\noindent\textbf{Level 3 Course-level Engagement Report.} The course-level report consolidates engagement data into line graphs to present individual engagement evolution. The LLM provides final ratings and actionable insights in three areas. First, to encourage collaborative moments, such as Session 1's Task 17 featured shared laughter and Session 3's Tasks 9-11 achieved synchronized learning with well-balanced collaborative work. Second, to monitor disengagement risks including Student 1's fatigue patterns, recurring disengagement that requires early intervention. Third, scaffolding strategies for three dimensions: cognitively, break tasks into shorter segments; emotionally, leverage Student 2's positive affect to stabilize group dynamics; and behaviorally, introduce visual engagement cues to maintain focus. Such course report helps instructors develop a comprehensive understanding of students' learning journey at both individual and group level. Importantly, the report is not limited to a single course. Instead, it can aggregate engagement data across multiple courses to generate semester-based engagement reports. This broader perspective enables instructors and academic advisors to identify cross-curricular patterns, such as disengagement in morning sessions or increased engagement in particular courses, thereby informing curriculum planning and long-term student support strategies.

\begin{figure*}[t!]
\includegraphics[width=\linewidth]{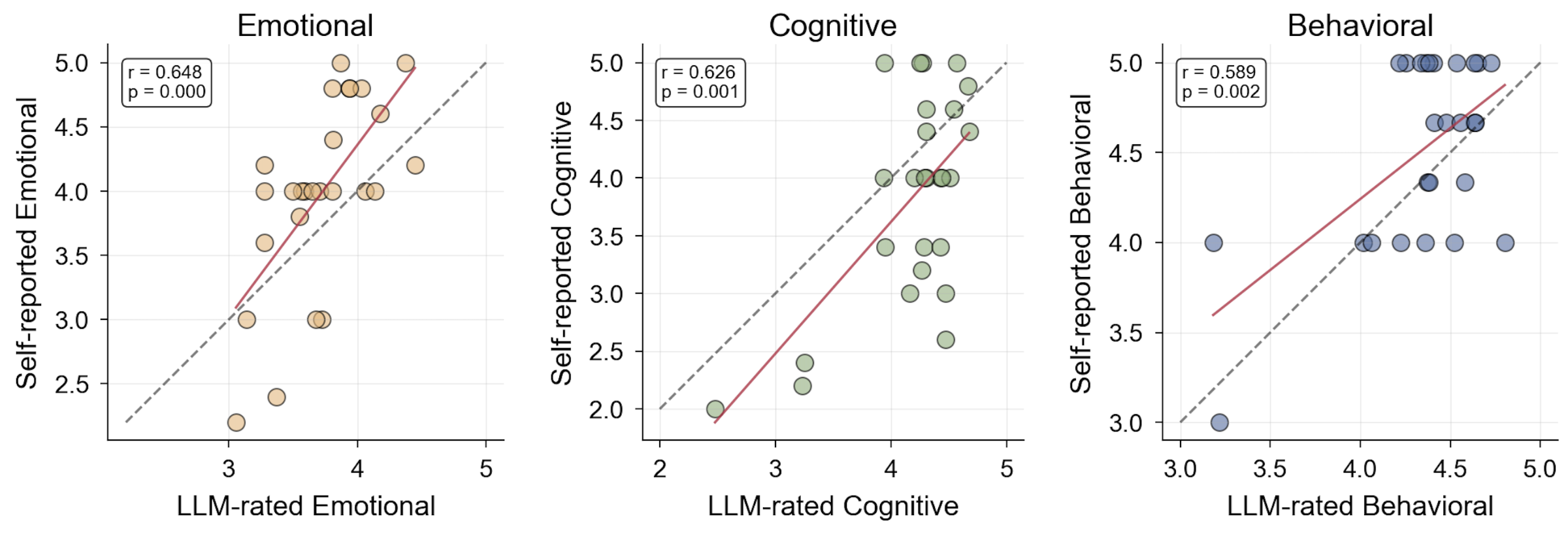}
\caption{Correlation between LLM-rated and self-reported engagement across emotional, cognitive, and behavioral dimensions.}
\label{Fig:cor_3d}
\vspace{-0.3cm}
\end{figure*}

\subsection{Correlation Analysis Results}
Participants demonstrated high engagement across all three
dimensions. LLM-rated engagement was positively correlated with
students' self-reported engagement (Figure~\ref{Fig:cor_3d}):
emotional ($r = 0.66$, $p < .001$), cognitive
($r = 0.64$, $p < .001$), and behavioral
($r = 0.59$, $p < .01$). These correlations provide evidence
of convergent validity for LLM-based engagement assessment.
LLM ratings also showed wider distributions and more outliers
at the lower end, suggesting that they may capture disengagement
that retrospective self-reports overlook. However, this
interpretation requires further validation, as differences
in rating distributions alone do not establish greater
sensitivity to disengagement.

\section{Discussion and Implication}
\subsection{Collaborative Engagement Patterns} 
An interesting finding from the case study is that while early engagement seems asynchronous between partners, one partner's sustained emotional engagement serves as a regulatory anchor that gradually increases the other's cognitive and behavioral participation over time. In our example, Student 2’s consistent positivity acted as a stabilizing factor for the group. Student 1, on the other hand, although less engaged, showed gradual increases during tasks. This pattern provides empirical evidence for socially regulated learning theory \cite{hadwin2017self,jarvela2016socially}, which posits that group members collectively monitor and adjust emotional states to maintain productive conditions. 

\subsection{Ambiguity in Visual Cue Interpretation}
Prior research reported that automated facial analysis systems exhibited higher error rates for children \cite{gupta2016daisee}. For example, a furrowed brow may indicate frustration, confusion, or physical discomfort, but also indicate deep cognitive processing. To address this challenge, our framework incorporates several indicators that triangulate pattern interpretation and partially mitigate misclassification risks. First, instead of relying on isolated cues, we integrate multiple modalities. A furrowed brow accompanied by sustained screen attention and task-focused dialogue is more reliably interpreted as concentration. Second, our LLM-based analysis generates descriptive engagement profiles rather than binary classifications, allowing educators to apply contextual judgment. Third, the hierarchical aggregation from task to session to course level naturally smooths momentary misclassifications, as engagement patterns emerge from accumulated evidence rather than isolated observations.

\subsection{Scalability to Larger Collaborative Groups}
Our current framework was developed and validated in the context of pair programming. We discuss here the generalizability and challenges of scaling to larger group configurations.
From a technical aspect, facial expression and emotion detection can be adapted to larger groups; however, gaze patterns may introduce additional difficulties. For example, students may attend to different partners, subgroups may form, and the spatial positioning required to capture all participants' faces simultaneously becomes more important. Joint attention becomes more ambiguous in large groups, which require additional definitions and criteria for pattern recognition. Theoretically, engagement in larger groups may function differently than in pairs. Research on small group dynamics suggests that social loafing becomes more prevalent as group size increases \cite{north2000social}, that students assume specialized roles (e.g., leader, skeptic, recorder) in collaboration. Our finding that emotionally stable members compensate for less engaged peers would likely manifest differently in larger configurations, where multiple regulatory relationships could develop simultaneously \cite{jarvela2016socially}. Despite these challenges, we believe the architecture of our framework provides a foundation for scaling and can extend to additional modalities with appropriate prompt engineering.

\subsection{Implications}
Our framework demonstrates that engagement is not merely a stable individual characteristic but a dynamic, fluctuating state that evolves across learning trajectories. In addition, our LLM-based approach addresses the ``interpretability gap'' in MMLA by generating theory-grounded, descriptive narratives that explain engagement fluctuations, and bridge computational pattern recognition with established theory constructs. This method provides a replicable template for future research in diverse contexts, age groups, and subject domains. For practitioners, our engagement reports enable real-time and evidence-based interventions by identifying engaged moments and disengagement patterns, and providing actionable scaffolding strategies grounded in engagement theory. The report does not intend to increase teachers' burden to read them one by one; instead, it aims to help educators efficiently identify key patterns and access relevant details only when needed. Beyond individual classrooms, the framework also supports professional development by providing concrete exemplars of productive collaboration and helping teachers develop observational skills to recognize students' disengagement signals.

\section{Conclusion}
This study introduces a novel MMLA framework that leverages LLMs to dynamically recognize and interpret engagement patterns in collaborative contexts. By integrating verbal dialogue with non-verbal behavioral cues, including facial expressions, gaze patterns, and emotional states, our approach moves beyond traditional static scoring methods to capture the evolving, multidimensional nature of student engagement. Nonetheless, we acknowledged several limitations. First, the relatively small sample size limits statistical power and may constrain the generalizability of our findings. Second, we acknowledge biases in automated facial analysis systems. Facial recognition exhibits documented performance disparities across race, gender, and age, with particularly high error rates for children whose expressions differ from adult-centric training data. Future research should validate this framework with larger, demographically diverse samples across different educational contexts and longer intervention periods. More effort should be invested including examining prediction accuracy across demographic characteristics, developing child-specific models, and establishing fairness-aware MMLA protocols.

\bibliography{References}
\clearpage
\onecolumn

\appendix
\section{Engagement Mapping and Rating Rubric}
\label{sec:appendixA}

\begin{table}[H]
\centering
\small
\setlength{\tabcolsep}{4pt}
\renewcommand{\arraystretch}{1.15}
\begin{tabularx}{\textwidth}{
    >{\raggedright\arraybackslash}p{0.12\textwidth}
    YYYY
}
\toprule
\textbf{Dimension}
& \textbf{Facial expressions}
& \textbf{Gaze patterns}
& \textbf{Emotion indicators}
& \textbf{Dialogue indicators} \\
\midrule

\textbf{Cognitive engagement}
&
AU4 and AU7 may indicate concentration or cognitive effort.
AU1, AU2, and AU5 may accompany surprise, uncertainty,
or realization.
&
Sustained attention to task-relevant resources supports
cognitive engagement when accompanied by evidence of
reasoning or problem-solving.
&
Task-related surprise or emotional changes provide
contextual evidence of cognitive processing; emotion
categories alone do not establish cognitive engagement.
&
Explanations, justifications, elaborations, relevant
questions, and strategic help-seeking indicate investment
in understanding. 
\\
\addlinespace

\textbf{Emotional engagement}
&
AU6 and AU12 may indicate positive affect.
AU15 and AU17 may provide evidence of negative affect.
&
No standalone rating criterion.
Gaze provides context for interpreting emotional responses.
&
Task-related enjoyment, interest, and appropriately
timed surprise support affective involvement.
Interpret negative or neutral expressions alongside
participation and dialogue.
&
Expressions of interest, enjoyment, encouragement,
and support indicate affective involvement.
Persistent antagonism or explicit disinterest may
indicate reduced emotional engagement.
\\
\addlinespace

\textbf{Behavioral engagement}
&
AU25, AU26, and AU27 may accompany speaking or expressive
participation; corroborate them with audio or dialogue
evidence.
&
Attention to the screen, learning resources, or partner,
together with coordinated gaze shifts, supports task
participation.
&
No standalone rating criterion.
Emotional expressions provide context for observed
participation.
&
Task-relevant contributions, responsive turn-taking,
coordination, and continued participation indicate
engagement. Prolonged off-task talk 
indicates reduced participation.
\\

\bottomrule
\end{tabularx}
\caption{Mapping engagement dimensions to multimodal indicators.
All indicators are interpreted in relation to task context
and other available evidence.}
\label{tab:engagement-mapping}
\end{table}

\begin{table}[H]
\centering
\small
\setlength{\tabcolsep}{5pt}
\renewcommand{\arraystretch}{1.15}
\begin{tabularx}{\textwidth}{
    >{\raggedright\arraybackslash}p{0.12\textwidth}
    YYY
}
\toprule
\textbf{Rating}
& \textbf{Cognitive engagement}
& \textbf{Emotional engagement}
& \textbf{Behavioral engagement} \\
\midrule

\textbf{1: Very low}
&
Little observable investment in understanding;
contributions are predominantly irrelevant or show
minimal reasoning despite opportunities to contribute.
&
Repeated expressions of disinterest or antagonism
accompany withdrawal from the task or collaboration.
&
Predominantly off-task behavior or prolonged
nonparticipation despite opportunities to participate.
\\
\addlinespace

\textbf{2: Low}
&
Occasional relevant contributions, with limited
explanation, elaboration, or problem-solving.
&
Limited expressions of interest or support;
adverse reactions repeatedly interrupt involvement.
&
Intermittent task participation, with frequent
off-task episodes or limited responsiveness.
\\
\addlinespace

\textbf{3: Moderate}
&
Relevant questions or explanations occur intermittently;
reasoning and problem-solving are uneven.
&
Some expressions of interest, enjoyment, or support,
with variable affective involvement.
&
Generally participates in the task, with occasional
lapses in attention or coordination.
\\
\addlinespace

\textbf{4: High}
&
Frequent explanations, justifications, or strategic
questions demonstrate sustained investment in understanding.
&
Sustained interest, enjoyment, or supportive interaction;
setbacks are followed by renewed involvement.
&
Consistent task participation, responsive coordination,
and persistence, with few off-task episodes.
\\
\addlinespace

\textbf{5: Very high}
&
Sustained, elaborated reasoning; contributions connect
ideas, evaluate alternatives, or revise strategies.
&
Sustained and pronounced affective involvement,
including enthusiasm, encouragement, and constructive
responses to challenges.
&
Sustained, proactive participation and persistence;
contributions consistently advance the task and
support coordination.
\\

\bottomrule
\end{tabularx}

\medskip
\begin{minipage}{\textwidth}
\footnotesize
\textit{Note.}
Each engagement dimension is rated separately within
the defined task segment, considering the frequency,
duration, and quality of relevant evidence.
Missing or unobservable evidence is recorded as
insufficient evidence rather than assigned a low score.
Neutral expressions, negative emotions, or silence alone
do not establish low engagement.
\end{minipage}

\caption{Five-point rating rubric for cognitive, emotional,
and behavioral engagement.}
\label{tab:engagement-rubric}
\end{table}

\end{document}